\documentclass[aps,reprint,prb,twocolumn,groupedaddress,floatfix,longbibliography]{revtex4-2}
\usepackage{amsmath,amssymb}
\usepackage{graphicx}
\usepackage[colorlinks=true, allcolors=blue]{hyperref}
\usepackage{siunitx}
\usepackage{tikz}
\usepackage{pgf}
\usepackage{booktabs}
\usepackage{placeins}

\def\plotdirectory{figures/paper}

\def\coolstem{eg_2p_vdc15_cooling}
\def\dahsixstem{dah_paired_vnn_326}
\def\dahsevenstem{dah_paired_vnn_327}
\newcommand{\generatefigure}[2]{%
  \includegraphics[width=#2]{\plotdirectory/#1.pdf}%
}

\newcommand{\clusterfiveweightstrue}{}
\clusterfiveweightstrue

\usepackage{xcolor}
\definecolor{colorDx2y2}{HTML}{FF5E00}
\definecolor{colorDz2}{HTML}{8B0056}
\definecolor{colorOp}{HTML}{00C4CC}

\begin{document}

\title{Intriguing multiorbital physics in reduced bilayer \texorpdfstring{La$_3$Ni$_2$O$_6$}{La3Ni2O6}}
\author{Janusch Fiedler}

\affiliation{Institut f\"ur Theoretische Physik III, Ruhr-Universit\"at Bochum, D-44780 Bochum, Germany}
\author{Frank Lechermann}

\affiliation{Institut f\"ur Theoretische Physik III, Ruhr-Universit\"at Bochum, D-44780 Bochum, Germany}

\begin{abstract}
The reduced bilayer nickelate La$_3$Ni$_2$O$_6$ is experimentally characterized as a small-gap insulator with sizeable local moments but no evidence of long-range magnetic order down to the lowest temperatures, rendering a conventional Mott
scenario unlikely. Its low-energy physics is here investigated on a model-Hamiltonian level based on realistic dispersions from density functional theory. Different model settings are studied by dynamical mean-field theory (DMFT) and its cluster extension (CDMFT). Oxygen degrees of freedom are either treated in a fully-downfolded way within an effective Ni-$e_g$ model or by retaining O$(2p)$ in a $dp$-modeling scheme. Moreover, the effect of nonlocal Coulomb interactions is additionally explored in the CDMFT solutions. We find an orbital-selective $d_{x^2-y^2}$ Mott regime with strong non-Fermi-liquid character of the remaining $d_{z^2}$ carriers in single-site DMFT. On the other hand, a complete but sophisticated Mott scenario with on-site localized $d_{x^2-y^2}$ and $d_{z^2}$ electrons localized in the interlayer antibonding state is revealed on the CDMFT level. The complex solution landscape on the model-Hamiltonian level is discussed in conjunction with results from experiment and previous realistic-DMFT studies.
\end{abstract}
\maketitle

\section{Introduction}
\begin{figure}[t]
    \centering
    \generatefigure{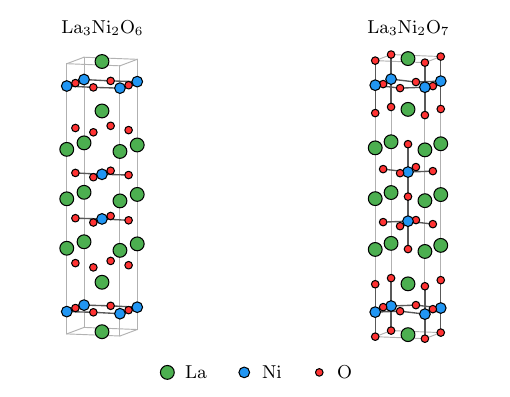}{\linewidth}
    \caption{Structural comparison of nickelate bilayer systems. Reduced-RP La$_3$Ni$_2$O$_6$ (left) and high-pressure RP La$_3$Ni$_2$O$_7$ (right).}
    \label{fig:structure_comparison}
\end{figure}

Nickelate superconductivity has become an emerging challenge in the arena of condensed matter 
physics~\cite{li19,Sun2023_Signatures}. One unique aspect of its phenomenology is the existence of two families of superconducting compounds with apparently different Ni oxidation states, namely reduced Ruddlesden Popper (RP) materials hosting Ni$^{+}$ ions, and original RP systems dominated by Ni$^{2+}$ ions.
The reduced bilayer La$_3$Ni$_2$O$_6$ (see Fig.~\ref{fig:structure_comparison}, left) with nominal Ni$^{1.5+}$ oxidation state serves as a unique example. It shares the bilayer structure of the high-pressure RP superconductor La$_3$Ni$_2$O$_7$ with highest nickelate $T_c$ (see Fig.~\ref{fig:structure_comparison}, right), while lacking the apical oxygen atoms as in infinite-layer nickelates.

Powder samples of La$_3$Ni$_2$O$_6$ were first reported by Poltavets {\sl et al.}~\cite{Poltavets06,Poltavets09}, and described as semiconducting with absence of magnetic order down to 4\,K. Nuclear magnetic resonance experiments~\cite{roberts-warren13} confirmed
the lack of metallicity and static order in this reduced bilayer. Transport measurements indicate localized states near low energy, and more recently activation energies of 54--100\,meV were reported~\cite{liu23}. These activation energies were also confirmed in a very recent study of single-crystal La$_3$Ni$_2$O$_6$~\cite{326-junjie}, reporting furthermore spin-glass behavior at low $T$.

\begin{figure}[t]
    \centering
    \generatefigure{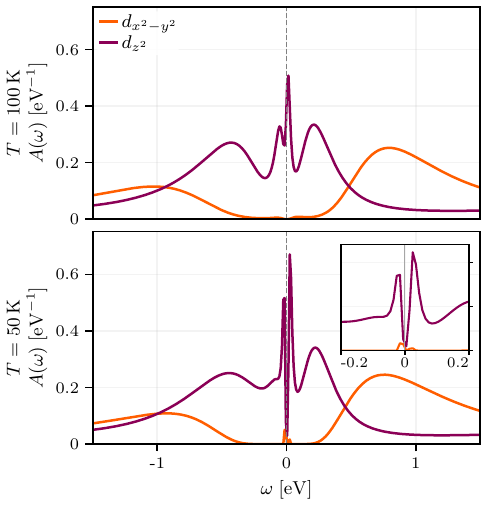}{\linewidth}
    \caption{First-principles local Ni-$e_g$ spectra adapted from Ref.~\onlinecite{Lechermann2025_Interplay} at $T=100$\,K and $T=50$\,K. The narrow $d_{z^2}$ (pseudo)gap at $T=50$\,K and the larger $d_{x^2-y^2}$ Mott gap identify orbital-distinct correlation behavior.}
    \label{fig:lecher_spectra}
\end{figure}

Early density functional theory (DFT) plus Hubbard $U$ calculations yielded a metallic state for La$_3$Ni$_2$O$_6$~\cite{Poltavets09}. A follow-up DFT+$U$ study predicted a charge-ordered Ni$^{+}(S=1/2)$/Ni$^{2+}(S=0)$ insulating ground state with magnetic order~\cite{botana16} and a charge gap of 550\,meV, an order of magnitude larger than the lower transport activation energy. Further
DFT+$U$ calculations~\cite{sarkar11,Pardo2011_Molecular,zhanglin23} discussed the issue of competing magnetic ground states, including the effect of pressure. 
It is generally believed that the Ni-$e_g$ orbitals of the Ni$(3d)$ shell, i.e. $d_{x^2-y^2}$ and $d_{z^2}$, are key to the low-energy physics of the reduced-RP bilayer with nominal $d^{8.5}$ filling.
Pardo and Pickett proposed a $d_{z^2}$-based molecular-orbital picture to
describe the presumably insulating state~\cite{Pardo2011_Molecular}. A realistic dynamical mean-field theory (DMFT) investigation including a self-interaction correction (SIC) on oxygen (within the DFT+sicDMFT approach described in ~\cite{lechermann19}) identifies two relevant correlation-induced energy scales in the paramagnetic La$_3$Ni$_2$O$_6$ electronic one-particle spectrum~\cite{Lechermann2025_Interplay} (cf. Fig.~\ref{fig:lecher_spectra}). The first is an approximately \SI{0.85}{\electronvolt} Ni-$d_{x^2-y^2}$ orbital-selective Mott gap~\cite{goodenough82,anisimov02} and the second a much smaller, approximately \SI{50}{\milli\electronvolt}, Ni-$d_{z^2}$ (pseudo)gap developing around \SI{100}{\kelvin}, close in scale to the lower transport activation energy. A suggestive possible interacting scenario could include the scattering of flat-band $d_{z^2}$ carriers at localized $d_{x^2-y^2}$ moments via Hund exchange, consistent with a ferromagnetic Kondo-lattice picture~\cite{florens04} in an orbital-selective Mott regime~\cite{Biermann2005_NonFermiLiquid}. Alternatively, there are also two standard DFT+DMFT studies, describing the system either as a conventional paramagnetic metal~\cite{labollita22} or as an antiferromagnetic insulator with a small charge gap of 88\,meV~\cite{liumin26}. Furthermore, a realistic weak-coupling perspective on possible superconductivity in metallic La$_3$Ni$_2$O$_6$ upon hole doping has been recently put forward by Kamiyama {\sl et al.}~\cite{kamiyama26}. Superconducting instabilities at strong coupling in hole-doped La$_3$Ni$_2$O$_6$ were described in the DFT+sicDMFT study of Ref.~\onlinecite{Lechermann2025_Interplay}.

In order to reveal deeper insights into the puzzling correlation physics of La$_3$Ni$_2$O$_6$, we  
provide a DFT-inspired model-Hamiltonian study utilizing single-site DMFT and cluster-DMFT in the paramagnetic regime. While the single-site solutions are dominated by orbital-selective-Mott and strong non-Fermi-liquid (NFL) physics, the cluster-description stabilizes a complete Mott-insulating state with notably localized antibonding Ni-$d_{z^2}$ electrons at strong coupling. Moreover, the relevance of including O$(2p)$ on the model level and the effect of nonlocal interactions are examined. The work closes with a comparison to the low-energy physics in high-pressure La$_3$Ni$_2$O$_7$.

\section{Models and methodology}
\begin{figure*}[t]
  \centering
  \generatefigure{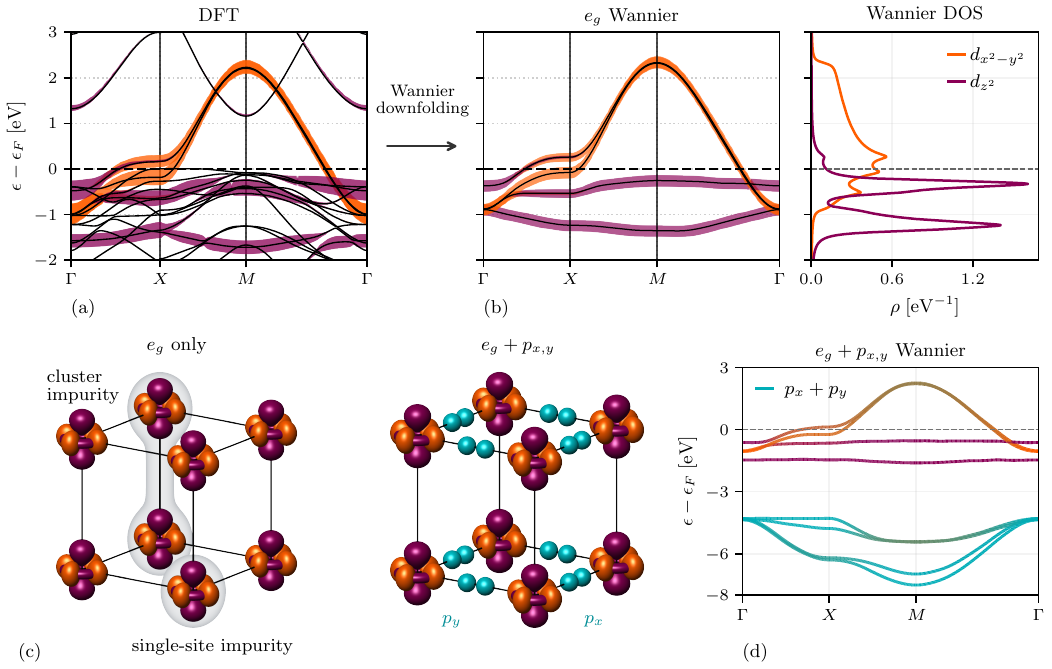}{\linewidth}
  \caption{Low-energy models of La$_3$Ni$_2$O$_6$.
  (a) DFT bands and (b) bare four-orbital Ni-$e_g$ Wannier dispersion with their adjacent
  noninteracting DOS $\rho$. 
  (c) Schematic Ni-$e_g$ orbitals and the single-site vs interlayer-dimer (grey highlight)
  impurity geometries (left) and in-plane O($p_x,p_y$) extension (right). (d) Eight-orbital $e_g+p_{x,y}$ Wannier dispersion. Orange, magenta and cyan denote nickel $d_{x^2-y^2}$, $d_{z^2}$ and oxygen
  $p_x+p_y$ character, respectively; mixed band colors indicate mixed
  character. Orbital shapes are schematic,
  and no plots of the actual Wannier orbitals.}
  \label{fig:downfolding}
  \label{fig:dft_u0}
  \label{fig:orbitals}
  \label{fig:eg_model}
\end{figure*}

Low-energy model Hamiltonians based on the Ni-$e_g$ manifold are constructed, whereby the dispersions are built from the DFT viewpoint (see Ref.~\onlinecite{Lechermann2025_Interplay} for details). To this end, maximally localized Wannier functions for Ni-$d_{x^2-y^2}$ and Ni-$d_{z^2}$ in both layers of the bilayer primitive cell are constructed from 
the DFT Kohn-Sham states. In the following, the notation $x\equiv d_{x^2-y^2}$ and $z\equiv d_{z^2}$ for the Ni-$e_g$ orbitals will be used for indices throughout.
The corresponding tight-binding (TB) Hamiltonian is denoted by $H_0(\mathbf{k})$, and the resulting TB dispersion in comparison to the DFT bands is shown in Fig.~\ref{fig:downfolding}(a,b). Note that the Ni-$t_{2g}$ states are located below the Fermi level and the total Ni-$e_g$ bilayer occupation amounts to five electrons, i.e. a 5/8 $e_g$ filling is realized at stoichiometry. The Wannier density of states (DOS) in Fig.~\ref{fig:downfolding}(b) makes clear that the $d_{z^2}$ orbitals are nearly completely filled on the DFT level. This is due to the on-site crystal field splitting of the Ni-$e_g$ Wannier Hamiltonian, which is
$\Delta_{\mathrm{cf}}\equiv\epsilon_x-\epsilon_z=1.325\,\mathrm{eV}$,
so the $d_{z^2}$ level lies well below the $d_{x^2-y^2}$ level. The nearest-neighbor in-plane
intraorbital hoppings amount to $t_{xx}^{\parallel}=-0.388\,\mathrm{eV}$ and
$t_{zz}^{\parallel}=+0.023\,\mathrm{eV}$, with interorbital magnitude of size
$|t_{xz}^{\parallel}|=0.048\,\mathrm{eV}$, whereas the vertical dimer
hoppings read $t_{xx}^{\perp}=-0.036\,\mathrm{eV}$ and
$t_{zz}^{\perp}=-0.430\,\mathrm{eV}$.
Thus the $d_{x^2-y^2}$ orbital has the larger direct in-plane hopping, while the
dominant $d_{z^2}$ hopping connects the two layers. A more detailed overview is given in
Table~\ref{tab:wannier_hoppings} of Sec.~\ref{sec:comparison}. Note that the orbital-resolved bandwidths are $W_z\sim 2.6$\,eV and $W_x\sim 3.2$\,eV.

The complete effective Ni-$e_g$ model Hamiltonian is given by $H=H_0+H_{\rm int}$,    
with the interacting part using the local Coulomb repulsion $U$ and the local Hund exchange $J_{\rm H}$ in Slater-Kanamori form as
\begin{equation}
\begin{aligned}
H_{\rm int} &=U\sum_{i,m=x,z} n_{i m\uparrow} n_{i m\downarrow}+U'\sum_{i\sigma} n_{i x\sigma} n_{i z\bar\sigma}\\
&\quad+(U'-J_{\rm H})\sum_{i\sigma} n_{i x\sigma} n_{i z\sigma}\\
&\quad-J_{\rm H}\sum_i\bigl(c^\dagger_{i x\uparrow}c_{i x\downarrow}
                  c^\dagger_{i z\downarrow}c_{i z\uparrow}+\mathrm{h.c.}\bigr)\\
&\quad+J_{\rm H}\sum_i\bigl(c^\dagger_{i x\uparrow}c^\dagger_{i x\downarrow}
                  c_{i z\downarrow}c_{i z\uparrow}+\mathrm{h.c.}\bigr),
\end{aligned}
\label{eq:kanamori}
\end{equation}
where $c^\dagger_{im\sigma}$ creates an electron of spin $\sigma$ in orbital $m$ on Ni site $i$, $n_{im\sigma}=c^\dagger_{im\sigma}c_{im\sigma}$, and $\bar\sigma$ denotes the opposite spin. The interorbital repulsion is $U'=U-2J_{\rm H}$ for opposite spins and $U'-J_{\rm H}$ for parallel spins. We denote the spin operator of orbital $m$ by $\mathbf S_m$.

The interacting problem is solved in (multi-)single-site DMFT as well as by employing the cellular-cluster extension (CDMFT) (see
Fig.~\ref{fig:downfolding}(c) for an illustration). In the cluster treatment, the two-Ni-site interlayer cluster is employed,
therefore not violating translation invariance. Hence, while in the single-site framework a two-orbital problem of equivalent Ni sites is solved, an effective four-orbital
problem is tackled in the cluster approach. For the latter, the bonding (B)/antibonding (AB) basis is a natural representation of the Ni dimer without bridging oxygen in La$_3$Ni$_2$O$_6$. Therefore, the layer-resolved ($\ell=1,2$) operators $c^{(\dagger)}_{\ell m\sigma}$ are transformed into 
$c^{(\dagger)}_{\mathrm B m\sigma}=(c^{(\dagger)}_{1m\sigma}+c^{(\dagger)}_{2m\sigma})/\sqrt{2}$ and $c^{(\dagger)}_{\mathrm{AB}m\sigma}=(c^{(\dagger)}_{1m\sigma}-c^{(\dagger)}_{2m\sigma})/\sqrt{2}$ to write 
the Hamiltonian $H$ in this cluster basis~\cite{ryee24,labollita26}. We employ a continuous-time quantum Monte Carlo
impurity solver in the hybridization expansion scheme~\cite{Werner2006_CTHYB} as implemented in TRIQS/CTHYB~\cite{PARCOLLET2015398,Seth2016_CTHYB}
to solve the (C)DMFT problems with up to 10$^8$ Monte-Carlo sweeps. On the imaginary-frequency axis we use fermionic Matsubara frequencies $\omega_n=(2n+1)\pi T$. 
Local spectral functions $A(\omega)$ are obtained by maximum-entropy (MaxEnt) continuation using TRIQS/MaxEnt \cite{TRIQS_MaxEnt,Gubernatis1991_MaxEnt}. Momentum-resolved spectra and Fermi-level maps use Pad\'e continuation of the self-energy. To reduce sensitivity to the input Matsubara points, we average several causal Pad\'e continuations for the momentum-resolved spectra \cite{Schott2016_Pade}. 

To assess the effect of explicit O$(2p)$ degrees of freedom, an extended Emery-like model~\cite{emery87}, describing the two Ni-$e_g$ orbitals and two oxygen $p$ orbitals per layer, is additionally derived using the maximally localized Wannier framework for the kinetic part (cf. Fig.~\ref{fig:downfolding}(d)). Ideally, this extended model has a total electron count $2(n_d+n_p)=13$ per dimer for trivalent La. Here $n_d=n_x+n_z$ and $n_p=n_{p_x}+n_{p_y}$ are the Ni-$e_g$ and O$(2p)$ occupations per layer. Local Slater-Kanamori 
interactions within Ni-$e_g$ are again taken into account, while oxygen interactions are absorbed in a static double-counting (dc) shift
$V_{\rm dc}$.

As a reference, the standard fully localized limit (FLL) $V_{\rm dc}$ expression $V_{\rm dc}^{\mathrm{FLL}}=U\left(n_d-\tfrac12\right)-J_{\rm H}\left(\tfrac{n_d}{2}-\tfrac12\right)$
for $n_d=2.5$, $U=\SI{10}{\electronvolt}$ and $J_{\rm H}=\SI{1}{\electronvolt}$ reads $V_{\rm dc}^{\mathrm{FLL}}=\SI{19.25}{\electronvolt}$
per layer. We scan absolute $V_{\rm dc}=\SIrange{13}{19}{\electronvolt}$ in steps of \SI{1}{\electronvolt}, and increasing $V_{\rm dc}$ lowers both Ni-$e_g$ levels relative to O$(2p)$. The interacting Emery-like model for La$_3$Ni$_2$O$_6$ is solved in single-site DMFT, where the Ni-$e_g$ orbitals span the correlated subspace.
All models in this work are studied at their respective materials-stoichiometric fillings.
\begin{figure*}[!t]
  \centering
  \generatefigure{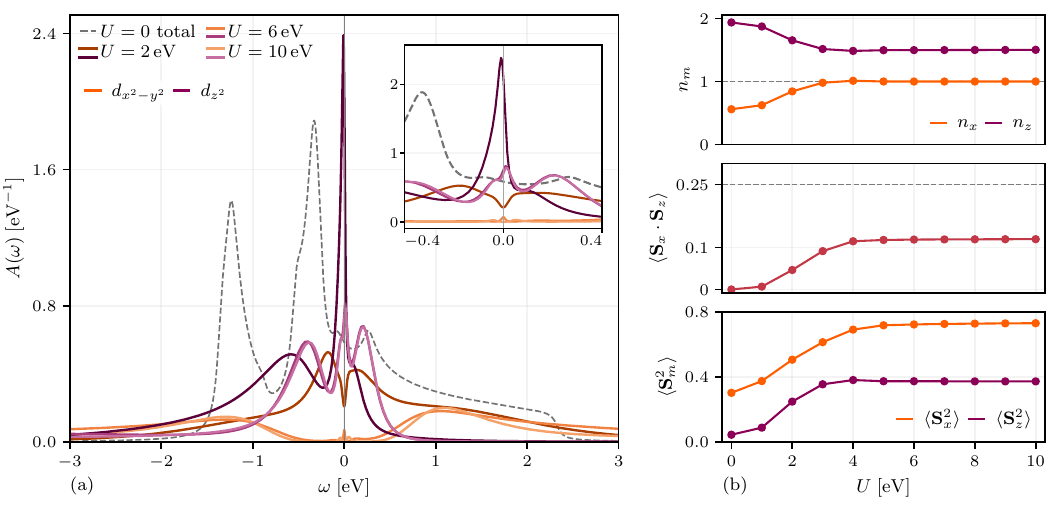}{\linewidth}
  \caption{Single-site DMFT interaction scan for the Ni-$e_g$ model at $T=100$\,K with $0\leq U\leq10$\,eV and $J_{\rm H}=\min(U/4,1\,\mathrm{eV})$. (a) Selected local spectra with a low-energy inset. The dashed gray curve is the total noninteracting DOS summed over both orbitals. (b) From top to bottom: spin-summed occupations per Ni, local interorbital spin correlation and orbital spin moments. Dashed lines mark half filling ($n_m=1$) and the maximum parallel spin correlation ($1/4$), respectively. A localized electron in one orbital has $\langle\mathbf S_m^2\rangle=3/4$.}
  \label{fig:u_spectra}
\end{figure*}

\section{Results for the interacting L\MakeLowercase{a}$_3$N\MakeLowercase{i}$_2$O$_6$ models}
\subsection{Single-site effective Ni-$e_g$ model}
\subsubsection{Effect of an increasing Hubbard $U$}
It was revealed in the previous DFT+sicDMFT investigation for a fixed interaction strength at strong coupling~\cite{Lechermann2025_Interplay} that the La$_3$Ni$_2$O$_6$ compound displays a substantial
orbital differentiation in the Ni-$e_g$ sector. This finding is reproduced on the model Hamiltonian level when increasing the Hubbard $U$ in the interval $[0,10]$\,eV, as shown by plotting the local $e_g$ spectral functions from single-site DMFT in Fig.~\ref{fig:u_spectra}(a). The system
is rather susceptible to electron correlations, as already for $U=2$\,eV the interacting spectra have significantly changed from the non-interacting DOS. One of the originally occupied $d_{z^2}$ peaks wanders to the Fermi level and the $d_{x^2-y^2}$ spectrum exhibits a sizeable pseudogap at low energy. 
Further increasing $U$ results in strong spectral-weight transfer from low energies into a broad high-energy background, particularly in the $d_{x^2-y^2}$ orbital. Most of the weight lost by the $d_{z^2}$ Fermi-level peak moves into the positive-energy side peak at $0.1$--$0.4$\,eV. Meanwhile, the $d_{x^2-y^2}$ spectrum develops a strong low-energy depletion consistent with an orbital-selective Mott transition (OSMT), with an estimate onset at a critical $U_c\sim 4$\,eV.
The remaining metallicity from $d_{z^2}$ is associated with a strongly reduced Fermi-level peak, rendering an obvious Fermi-liquid (FL) character questionable. But even for $U=10$\,eV the effective $d_{z^2}$ state does not show signatures toward an insulating regime, which differs from the DFT+sicDMFT result of a (pseudo)gapped $d_{z^2}$ state at strong coupling (cf. Fig.~\ref{fig:lecher_spectra}). 

Figure~\ref{fig:u_spectra}(b) shows the orbital occupations, the local interorbital spin correlation and the orbital moments of the effective Ni-$e_g$ states
with increasing $U$. As already notable from the substantial peak shifting in
the spectral function, local Coulomb interactions beyond DFT transfer charge
from $d_{z^2}$ to $d_{x^2-y^2}$ until the latter orbital becomes half filled and an OSMT may set in. The weakly positive $\langle\mathbf S_x\cdot\mathbf S_z\rangle$ indicates 
favorable parallel interorbital spin alignment in line with Hund-exchange physics. Whereas the strong localization tendencies of the $d_{x^2-y^2}$ electrons are underlined
by the local moment behavior $\langle\mathbf S_x^2\rangle$, the $d_{z^2}$ electrons remain
itinerant. These model results confirm for the most part the quite different behavior of both Ni-$e_g$ orbital sectors, revealed previously within DFT+sicDMFT.

\subsubsection{Temperature evolution and low-frequency self-energy}
\begin{figure}[!t]
    \centering
    \generatefigure{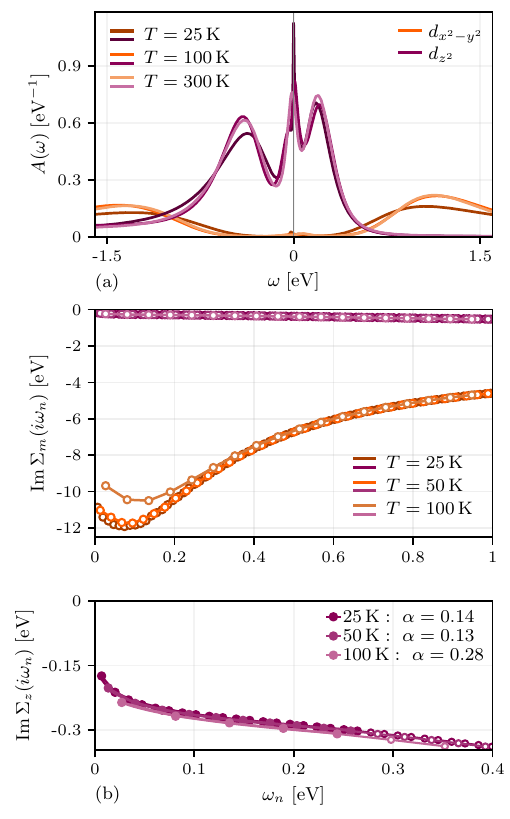}{\linewidth}
    \caption{Single-site DMFT data for $U=\SI{10}{\electronvolt}$, $J_{\rm H}=\SI{1}{\electronvolt}$ at different temperatures. (a) Local spectral functions 
    for $T=$\SIlist{25;100;300}{\kelvin}.
    (b) Orbital-resolved imaginary part of the Matsubara self-energy and low-frequency $\operatorname{Im}\Sigma_z(i\omega_n)$ with power-law fits below, both for $T=25,50,100$\,K.
    Filled points identify the first 20, 10 and 5 fitted frequencies at $T=25,50,100$\,K, respectively. Other points appear hollow.}
    \label{fig:scans}
    \label{fig:temperature_scan}
    \label{fig:sigma_powerlaw}
\end{figure}

To clarify especially the nature of the $d_{z^2}$ low-energy spectrum, we analyzed the corresponding data down to temperatures as low as $T=25$\,K
at large interaction strength $U=10$\,eV and $J_{\rm H}=1$\,eV (see Fig.~\ref{fig:scans}(a)). With the $d_{z^2}$ Fermi-level peak increasing during cooling, the metallic solution persists at $T=25$\,K and no
correlation-induced pseudogap opening takes place in this orbital channel. No striking $T$-induced changes are moreover observed in the Mott-insulating $d_{x^2-y^2}$ spectrum.

The analysis of the orbital-resolved Matsubara self-energy in Fig.~\ref{fig:scans}(b), however, reveals interesting characteristics. First, in line with the different spectral appearance, the imaginary part of the $d_{x^2-y^2}$ self-energy is much larger in absolute value and largely finite close to zero frequency, hence signalling Mottness. 
The seemingly unsuspicious $d_{z^2}$ self-energy carries in fact intricate physics,
as is already visible from the strong nonlinear bending at the lowest Matsubara frequencies.
We fitted the $d_{z^2}$ data to
\begin{equation}
\operatorname{Im}\Sigma_z(i\omega_n)=C\,\omega_n^\alpha+b,
\label{eq:powerlaw}
\end{equation}
where $C$ is a fit amplitude, $\alpha$ the dimensionless exponent, and $b$ an offset. 
For this standard fit, $\alpha\sim 1$ usually holds for conventional FL behavior.
The fit \mbox{constrains} $b\leq0$ and, as Fig.~\ref{fig:scans}(b) shows, yields
$\alpha$ values which strongly deviate from FL behavior. Thus, the subsystem of $d_{z^2}$-based electrons shows pronounced non-Fermi-liquid behavior in the fitted range.

\subsubsection{Orbital physics from varying the crystal field}
\begin{figure}[h]
    \centering
    \generatefigure{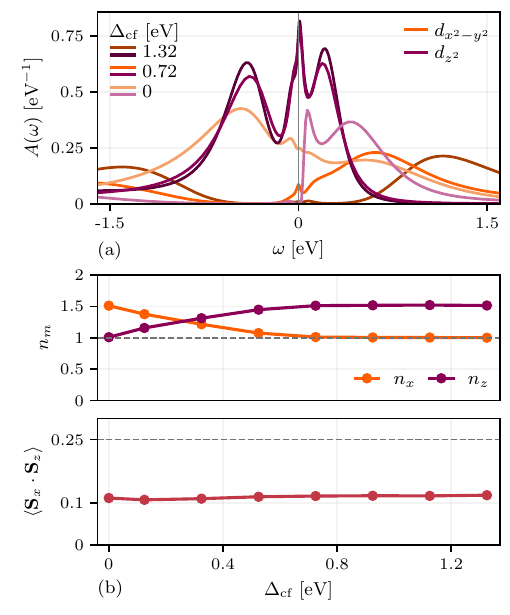}{\linewidth}
    \caption{crystal field scan in single-site DMFT at \SI{100}{\kelvin}, $U=\SI{10}{\electronvolt}$ and $J_{\rm H}=\SI{1}{\electronvolt}$. (a) Orbital-resolved
    spectral functions for different 
    $\Delta_{\mathrm{cf}}$ values. (b) Orbital-resolved occupation per Ni (top) and local interorbital spin correlation (bottom); the dashed line at $1/4$ marks the maximum parallel spin-alignment value.}
    \label{fig:crystal_field}
\end{figure}
In the original OSMT scenario of strongly correlated multiorbital systems with
different bandwidths, the metal-to-insulator transition in general cases of half-filled systems takes place in the narrower band~\cite{koga04}. Here $W_x>W_z$, but the OSMT occurs in the formally wider $d_{x^2-y^2}$ band. This is of course connected to the non-half-filled scenario and the associated crystal field splitting $\Delta_{\mathrm{cf}}$. 

In Fig.~\ref{fig:crystal_field}, we display strong-coupling results from varying the crystal field from the bare DFT value $\Delta_{\mathrm{cf}}\sim 1.32$\,eV to vanishing crystal field.
Near $\Delta_{\mathrm{cf}}=0$, the $d_{z^2}$ orbitals approach half filling with $n_z\simeq 1$ and $n_x\simeq 1.5$ per Ni site, and the crystal field splitting effectively enables a switch between the different orbital-filling scenarios (cf. Fig.~\ref{fig:crystal_field}(b)). Furthermore, for vanishing $\Delta_{\mathrm{cf}}$ the OSMT takes place in the $d_{z^2}$ subsystem while the $d_{x^2-y^2}$ one remains metallic, i.e. the reversed Mottness scenario compared to true La$_3$Ni$_2$O$_6$ sets in (see Fig.~\ref{fig:crystal_field}(a)). 
The local interorbital spin correlation remains nearly unchanged across these charge redistributions, always favoring weak parallel alignment between the Ni-$e_g$ spins due to Hund exchange.

\subsubsection{Influence of Hund exchange $J_{\rm H}$}
\begin{figure}[b]
    \centering
    \generatefigure{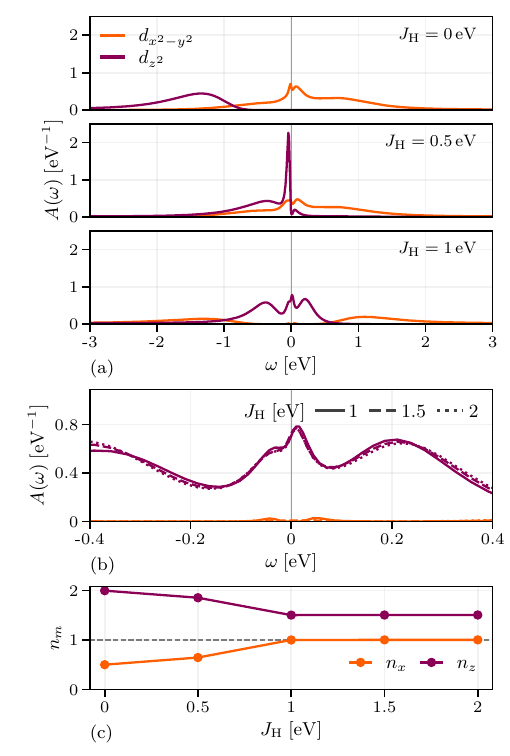}{\linewidth}
    \caption{Hund-exchange scan in single-site DMFT at
    $U=\SI{10}{\electronvolt}$ and $T=\SI{100}{\kelvin}$.
    (a) Local spectra for $J_{\rm H}=\SIlist{0;0.5;1}{\electronvolt}$.
    (b) Low-energy spectra for $J_{\rm H}=\SIlist{1;1.5;2}{\electronvolt}$,
    sharing a plot to note negligible change. (c) Spin-summed orbital occupations per Ni over the full exchange scan.
    The dashed line marks half filling, $n_m=1$.}
    \label{fig:hund_scan}
\end{figure}
\begin{figure}[t]
    \centering
    \generatefigure{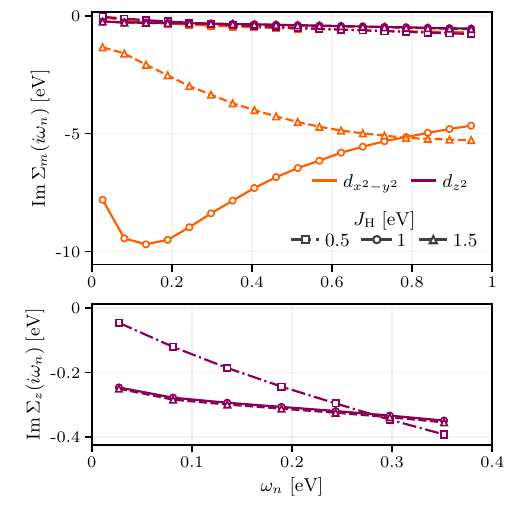}{\linewidth}
    \caption{Imaginary part of the Matsubara self-energy at
    $U=\SI{10}{\electronvolt}$ and $T=\SI{100}{\kelvin}$ for
    $J_{\rm H}=\SIlist{0.5;1;1.5}{\electronvolt}$.
    Top: Both Ni-$e_g$ orbitals over $0<\omega_n\leq\SI{1}{\electronvolt}$.
    Colors identify the orbitals, and line styles and markers identify $J_{\rm H}$.
    Bottom: An inset of the same $d_{z^2}$ data.}
    \label{fig:hund_matched}
\end{figure}
\begin{figure*}[!t]
    \centering
    \generatefigure{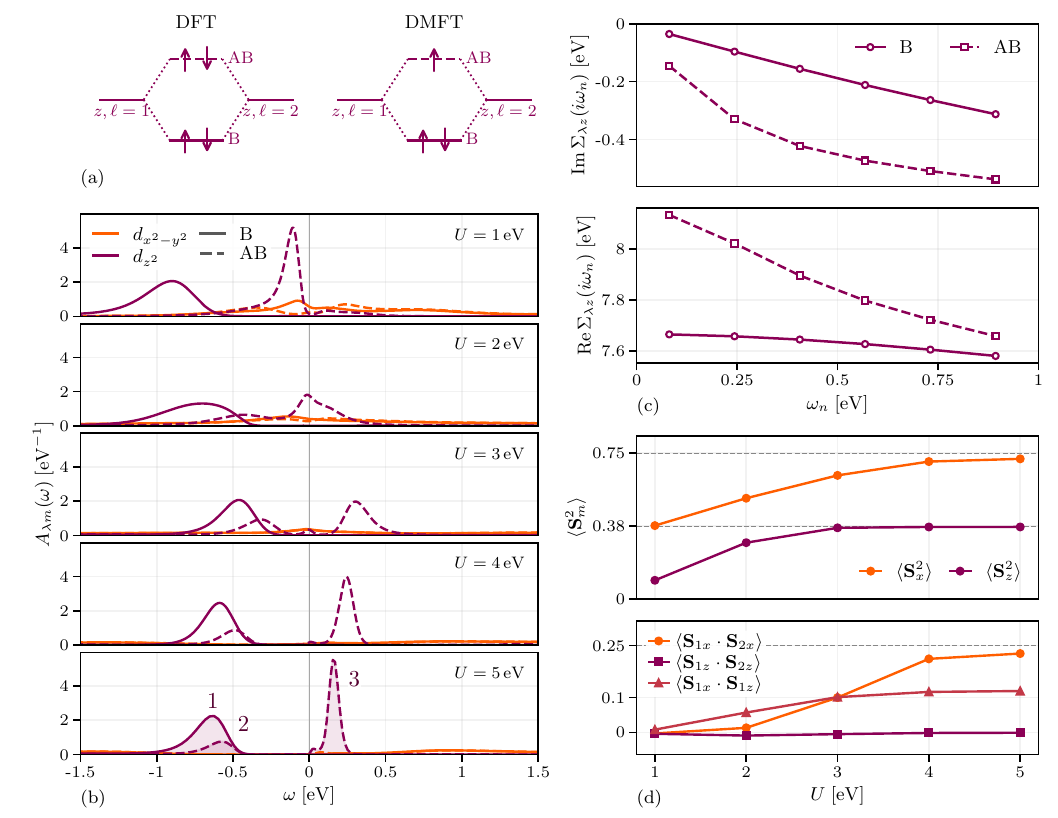}{\textwidth}
    \caption{Interlayer-cluster perspective on the correlation physics in the La$_3$Ni$_2$O$_6$ bilayer compound.
    (a) Idealized $d_{z^2}$ occupations in DFT and DMFT.
    The bonding (B) level remains generally filled, while the antibonding (AB) level
    becomes singly occupied in DMFT as one electron per dimer is transferred to the
    $d_{x^2-y^2}$ sector.
    (b) CDMFT spectral function at $T=300$\,K for $U=1$--$5$\,eV
    and $J_{\rm H}=\min(U/4,\SI{1}{\electronvolt})$.
    Solid(dashed) lines denote B(AB) orbitals.
    Numbers in the $U=5$\,eV panel mark occupied B-$d_{z^2}$ (1),
    occupied AB-$d_{z^2}$ (2), and unoccupied AB-$d_{z^2}$ (3) weight.
    (c) Imaginary and real parts of the cluster $z$ Matsubara self-energy
    at $U=\SI{5}{\electronvolt}$, $J_{\rm H}=\SI{1}{\electronvolt}$
    and \SI{300}{\kelvin}. Circles(squares) denote B(AB), respectively.
    (d) Top: Orbital-resolved local spin moment per Ni for increasing $U$.
    Dashed lines at $3/4$ and $3/8$ mark the maximum single-orbital moment
    at $n_m=1$ and $n_m=1.5$, respectively. Bottom: Interlayer and local interorbital spin correlations.
    The dashed line at $1/4$ marks the maximum for parallel spin-$1/2$
    alignment.}
    \label{fig:cluster_molecular_orbital}
\end{figure*}
The Hund exchange $J_{\rm H}$ is known to be a vital parameter in multiorbital correlation
physics~\cite{koga04,Biermann2005_NonFermiLiquid,WernerMillis2007,georges13}. Unless otherwise specified,
the value $J_{\rm H}=1$\,eV, reasonable for late-transition metal oxides such as nickelates, is used.
Smaller and larger values of $J_{\rm H}$ aside from this proper materials value are studied to assess the impact of the Hund exchange on the present physics, while keeping crystal field and hoppings as given by 
the Wannier downfolding. Note that, at fixed $U$, varying $J_{\rm H}$ also changes $U'=U-2J_{\rm H}$.

Setting $J_{\rm H}$ to zero leads to a nearly filled $d_{z^2}$ orbital and a metallic $d_{x^2-y^2}$ state
even at strong coupling, similar to the DFT scenario of orbital fillings (see Fig.~\ref{fig:hund_scan}).
Increasing $J_{\rm H}$ from there leads to electron transfer from $d_{z^2}$ to $d_{x^2-y^2}$, reaching $n_x\simeq1$ and $n_z\simeq1.5$ per Ni site at $J_{\rm H}=\SI{1}{\electronvolt}$. 
For $J_{\rm H}\geq\SI{1}{\electronvolt}$ we retain the $d_{z^2}$ metallic resonance, while the $d_{x^2-y^2}$ weight is strongly suppressed (c.f. Fig.~\ref{fig:hund_scan}(a,b)). The self-energies in Fig.~\ref{fig:hund_matched} support this orbital differentiation. Further increasing $J_{\rm H}$ to \SIlist{1.5;2}{\electronvolt} negligibly changes the local spectra and occupations (c.f. Fig.~\ref{fig:hund_scan}(b,c)), but the low-frequency magnitude of $\operatorname{Im}\Sigma_x$ decreases again from $J_{\rm H}=1$ to $1.5$\,eV (Fig.~\ref{fig:hund_matched}). 

Intuitively, the charge transfer reflects competition between the crystal field splitting, which here
favors occupation of $d_{z^2}$, and Hund exchange in Eq.~\ref{eq:kanamori}, which generally favors distribution of electrons among different orbitals with bias toward maximizing the general local spin moment~\cite{WernerMillis2007}. A realistic Hund exchange is therefore necessary to set the stage for the present $d_{x^2-y^2}$-driven OSMT.

\subsection{Interlayer cluster effective Ni-$e_g$ model}
\subsubsection{Local Coulomb interactions}
The interlayer Ni--Ni (quasi-)bond of multiorbital kind suggests correlations within this dimer as a natural extension of the purely local correlations within single-site DMFT. Intersite correlations and charge fluctuations can reshape the physics even when local occupations are only weakly affected. In particular, the $\sigma$-bond-based $d_{z^2}$ bonding (B) and antibonding (AB) molecular orbitals shall be significantly subject to nonlocal correlations. Note that these B-AB states also underlie the earlier molecular-insulator picture for La$_3$Ni$_2$O$_6$~\cite{Pardo2011_Molecular}. 

Figure~\ref{fig:cluster_molecular_orbital}(a) puts schematically forward our gathered results for the $d_{z^2}$-based occupation when going from DFT to single-site DMFT from an interlayer-cluster viewpoint.
In DFT, the Ni-$d_{z^2}$ orbitals on both Ni sites forming the interlayer two-site cluster are essentially filled, which reads as a complete filling of the corresponding $d_{z^2}$-based B-AB orbitals. As shown,
in single-site DMFT one electron of dominant $d_{z^2}$ character is transferred to the $d_{x^2-y^2}$ orbital sector for sizeable interaction strength. This reads as leaving a half-filled $d_{z^2}$-based AB orbital
behind from the interlayer-cluster viewpoint. Hence at strong coupling, a half-filled scenario emerges in the latter picture not only in the $d_{x^2-y^2}$ sector as in single-site DMFT, but also within the
$d_{z^2}$ AB sector.
Therefore nonsurprisingly, the interaction scan at $T=300$\,K for the orbital-resolved spectral functions
from CDMFT in Fig.~\ref{fig:cluster_molecular_orbital}(b) develops strong low-energy spectral suppression near $U=\SI{4}{\electronvolt}$, $J_{\rm H}=\SI{1}{\electronvolt}$ in both Ni-$e_g$ sectors, signalling
a metal-insulator Mott transition.
That this orbital-coherent Mott transition is indeed associated with the established half-filled scenario for the AB-$d_{z^2}$ orbital and the $d_{x^2-y^2}$ sector
for sizeable $U$ becomes clear from the B/AB spectral differentiation in Fig.~\ref{fig:cluster_molecular_orbital}(b). The integration performed for the $U=5$\,eV case, and shown via labels (B: 1 and AB: 2,3), results indeed in $\sim$2 electrons in the B-$d_{z^2}$ orbital and $\sim$ 1 electron for the AB-$d_{z^2}$ orbital. The spectral gap is of the order of $\SI{0.6}{\electronvolt}$. The cluster $d_{z^2}$ self-energy $\Sigma_{z}$ shown in Fig.~\ref{fig:cluster_molecular_orbital}(c)) has a larger imaginary part in magnitude and stronger low-frequency curvature in the AB than in the B sector, while the AB real part also displays a stronger frequency dependence towards low frequency. 

In line with the observed Mottness, Fig.~\ref{fig:cluster_molecular_orbital}(d) exhibits strong moment formation for both effective Ni-$e_g$ sectors, since for large interaction strength both approach the maximum value of $\langle\mathbf S_m^2\rangle$ for the associated local orbital occupations. For $d_{z^2}$, a finite local moment is compatible with electron localization in the AB
orbital. Furthermore, the interlayer spin correlations (cf. Fig.~\ref{fig:cluster_molecular_orbital}(d)) are most strongly ferro-like for the $d_{x^2-y^2}$ orbitals, whereas the $d_{z^2}$ spin correlation across the bilayer is negligible, possibly due to cancellation effects associated with the filled
B orbital. The strong favoring of interlayer parallel spin alignment in the $d_{x^2-y^2}$ sector may be explained by a double-exchange mechanism
involving the Hund $J_{\rm H}$, i.e. (virtual) hopping processes are supported by parallel local spin alignment.

\subsubsection{Influence of additional nonlocal Coulomb interactions\label{nonlocC}}
To check for the influence of Coulomb interactions beyond the local-Hubbard paradigm, we additionally included an interlayer Coulomb repulsion as well as
a density-assisted hopping (DAH) term~\cite{hubbard63,cam90,Kollar1996_Nagaoka} in the CDMFT treatment. Note that especially the latter nonlocal interaction usually emerges when downfolding a Coulomb-interacting lattice Hamiltonian \cite{PhysRevB.108.L161111}. It can also be understood as a bond-charge interaction which gives rise to the occupation-dependent hopping. Because of the decisive B/AB physics of the $d_{z^2}$ orbitals, we choose to introduce the DAH term as the interlayer $d_{z^2}$ hopping depending on the opposite-spin $d_{x^2-y^2}$ occupation.

The bond and density operators in the layer basis read
${\cal B}_\sigma=c^\dagger_{1z\sigma}c_{2z\sigma}+c^\dagger_{2z\sigma}c_{1z\sigma}$ and
${\cal Q}_{\bar\sigma}=n_{1x\bar\sigma}+ n_{2x\bar\sigma}$, with the DAH term then written as a sum over
unit cells $j$ as
\begin{equation}
H_{\mathrm{dah}}=t_{\mathrm{dah}}\sum_{j\sigma} {\cal B}_{j\sigma} {\cal Q}_{j\bar\sigma}\quad.
\label{eq:dah}
\end{equation}
\begin{figure}[t]
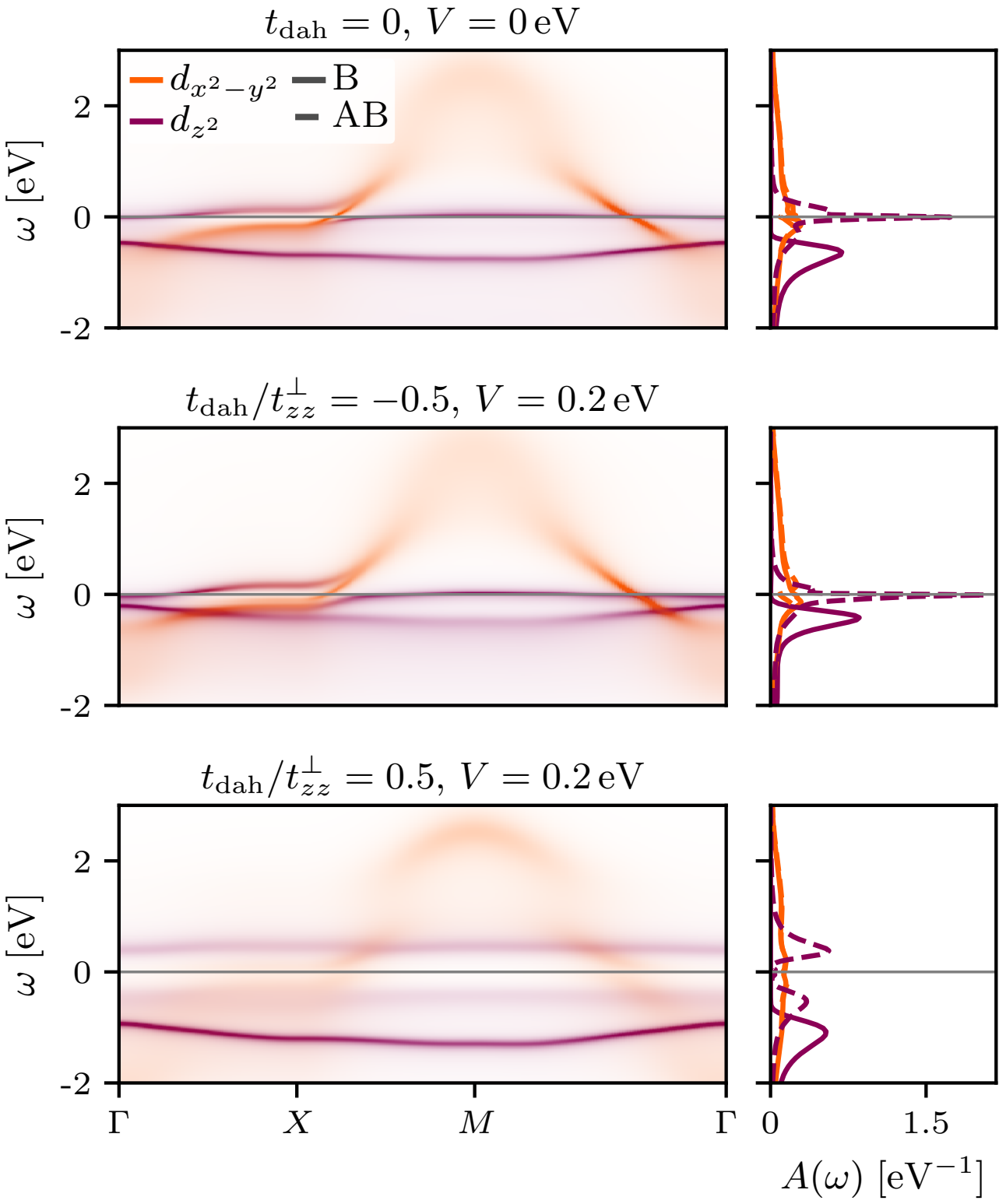

    \centering
    \generatefigure{\dahsixstem}{\linewidth}
    \caption{La$_3$Ni$_2$O$_6$ cluster spectra at $U=\SI{2}{\electronvolt}$, $J_{\rm H}=\SI{0.5}{\electronvolt}$ and \SI{100}{\kelvin}. Top: bare control, $t_{\mathrm{dah}}=V=0$. Middle: opposite-sign $t_{\mathrm{dah}}\simeq\SI{0.22}{\electronvolt}$. Bottom: same-sign $t_{\mathrm{dah}}\simeq-\SI{0.22}{\electronvolt}$. Both DAH rows use $V=\SI{0.2}{\electronvolt}$. Left column: orbital-resolved lattice Pad\'e $A(\mathbf k,\omega)$, with a common intensity scale. Right column: local MaxEnt spectra per spin and Ni; solid/dashed lines denote B/AB contributions, each carrying a factor $1/2$.}
    \label{fig:dah_comparison_326}
\end{figure}
Note that $H_{\mathrm{dah}}$ is diagonal in the B/AB basis. Since $|t_{xx}^{\perp}|\ll |t_{zz}^{\perp}|$ (Table~\ref{tab:wannier_hoppings}), with $t_{\perp,z}\equiv t_{zz}^{\perp}$, we include the density-assisted hopping only for the $d_{z^2}$-based orbitals in CDMFT. Note that replacing ${\cal Q}_{\bar\sigma}$ in Eq.~\eqref{eq:dah} by its expectation value provides a static estimate for the 
total effective interlayer $d_{z^2}$ hopping:
\begin{equation}
t_{\perp,z\sigma}^{\mathrm{eff}}\simeq t_{\perp,z}
        +t_{\mathrm{dah}}\langle {\cal Q}_{\bar\sigma}\rangle.
\label{eq:dah_static}
\end{equation}
To check the principal influence of the DAH term, we choose here $t_{\mathrm{dah}}/t_{\perp,z}=\pm1/2$,
i.e. both signs for $t_{\rm dah}$ are put to test. Since $t_{\perp,z}<0$, the same-sign choice 
increases the magnitude of the effective hopping in Eq.~\eqref{eq:dah_static}, whereas the opposite-sign choice reduces it. For the interlayer Coulomb repulsion between Ni sites we employ the standard form
\begin{equation}
H_{\mathrm{nn}}=V \sum_j n_{j1} n_{j2},
\end{equation}
with $n_\ell$ as the effective Ni-$e_g$ density operator of layer $\ell$.
\begin{figure*}[t]
    \centering
    \generatefigure{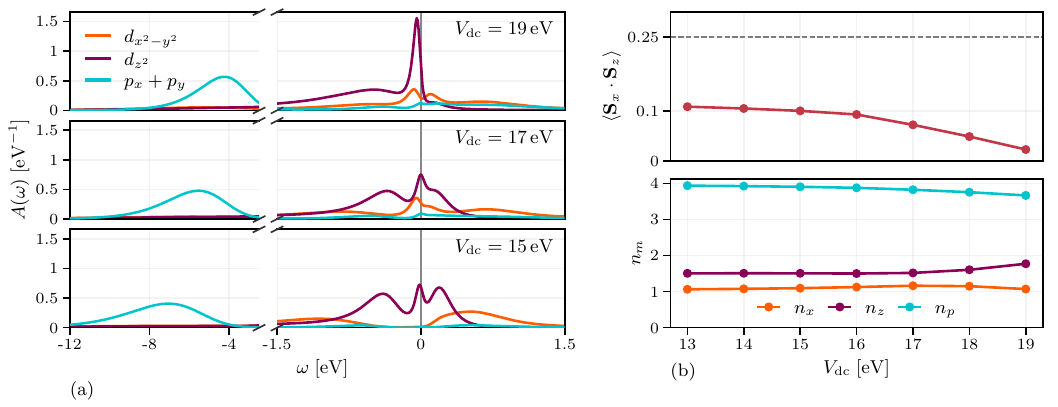}{\textwidth}
    \caption{Spectral functions and local observables for the
    $e_g+p_{x,y}$ Emery-like model of La$_3$Ni$_2$O$_6$ from
    single-site DMFT at $T=300$\,K, $U=10$\,eV,
    $J_{\rm H}=1$\,eV, and $U_p=0$.
    (a) Dependence of the spectral functions on $V_{\rm dc}$.
    Orange and magenta denote the Ni $e_g$ orbitals, and cyan shows
    the sum of the in-plane $p_x$ and $p_y$ spectra..
    (b) Local interorbital spin correlation and spin-summed Ni-$e_g$ and O$(2p)$ occupations per layer.}
    \label{fig:dc_scan_spectra}
    \label{fig:dc_scan_occupations}
\end{figure*}

We compare the different signs for $t_{\rm dah}$ for fixed $V=0.1U$ to the case of absent nonlocal interactions in view of the resulting $k$-resolved spectral functions in Fig.~\ref{fig:dah_comparison_326}. 
Note that without nonlocal terms, the chosen local Coulomb interactions $U=2$\,eV, $J_{\rm H}=0.5$\,eV
settle the model within CDMFT in the correlated-metallic regime (cf. Fig.~\ref{fig:cluster_molecular_orbital}(b) and the upper panel of Fig.~\ref{fig:dah_comparison_326}). An opposite-sign DAH term together with interlayer Coulomb interaction has only a moderate influence, by shifting the occupied B-$d_{z^2}$ state to lower energies and decreasing its coherence. For same-sign DAH,
the impact of the combined additional nonlocal terms is more severe. By transferring charge to $d_{x^2-y^2}$, the AB-$d_{z^2}$ state approaches half filling and a gap opens in this orbital sector. Hence, the chosen additional nonlocal terms may drive a possible OSMT for the $d_{z^2}$ orbitals with
$d_{x^2-y^2}$ remaining metallic. Yet the largely speculative character about the true degree of nonlocality in the interacting La$_3$Ni$_2$O$_6$ system renders a serious physics discussion in that direction rather
difficult.

\subsection{Single-site Ni-$e_g$+O$(2p)$ model}
\begin{figure}[b]
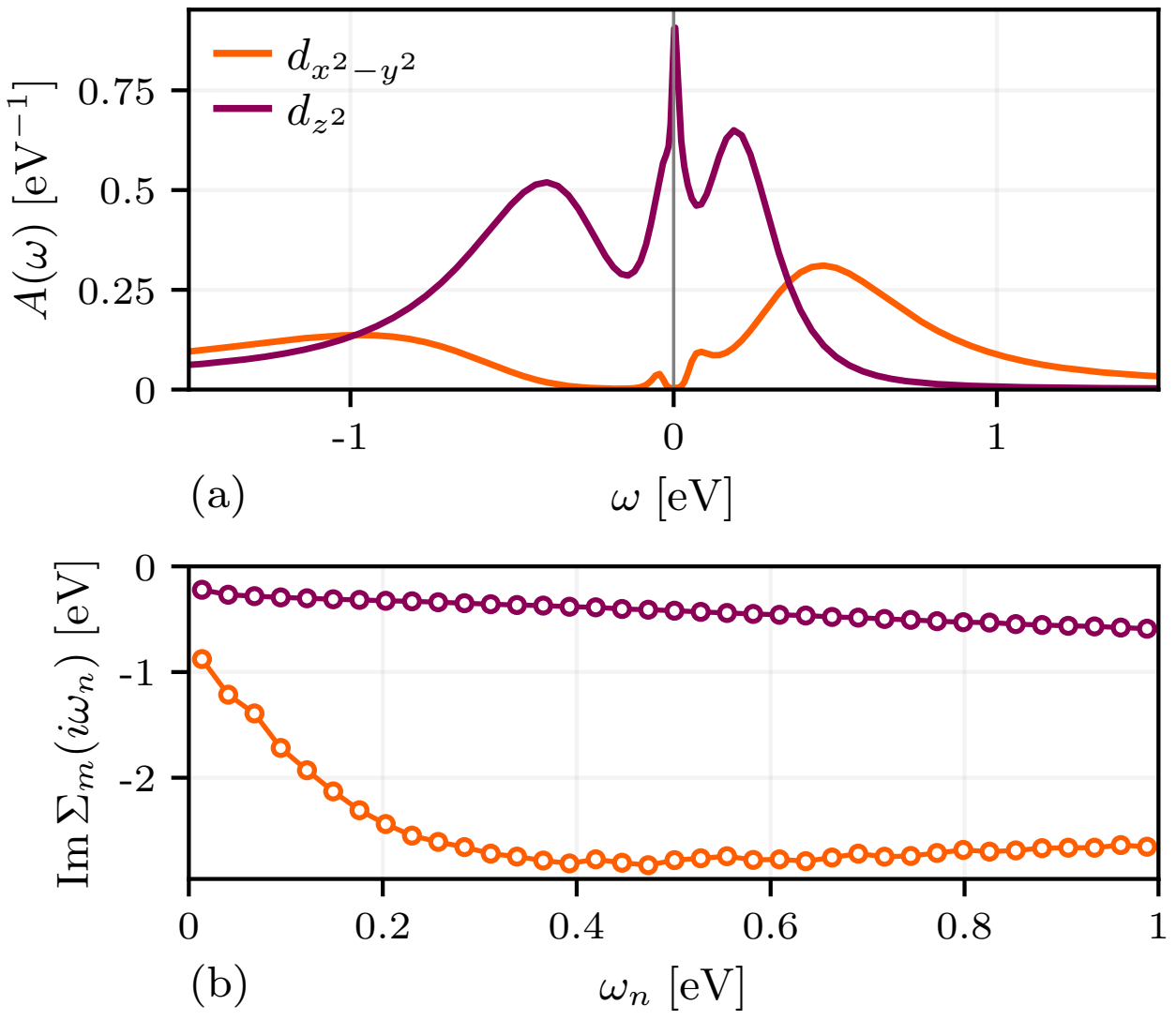

    \centering
    \generatefigure{\coolstem}{\linewidth}
    \caption{Low-temperature ($T=50$\,K) Ni-$e_g$ data in the $e_g+p_{x,y}$ model for $V_{\rm dc}=15$\,eV,  $U=10$\,eV, $J_{\rm H}=1$\,eV. (a) Spectral functions and (b) imaginary part of the Matsubara self-energy.}
    \label{fig:oxygen_cooling}
\end{figure}
As described in Sec.~II, an Emery-like model to include the O$(2p)$ degrees of freedom is also studied
for an assessment of the principal ligand influence beyond the minimal $e_g$-only downfolding. This $e_g+p_{x,y}$ model is supplemented with only local Coulomb interactions in the $e_g$ sector and solved within single-site DMFT, assuming a total integer filling of 13 electrons.

A key control parameter in this extended modeling is given by the double-counting correction potential $V_{\rm dc}$, since local Coulomb interactions are only explicitly incorporated for Ni-$e_g$. Increasing
$V_{\rm dc}$ enlarges charge transfer from O$(2p)$ towards Ni-$e_g$, as shown in Fig.~\ref{fig:dc_scan_spectra}(c), and a similar Ni-$e_g$ filling scenario as in the $e_g$-only model is reached for $V_{\rm dc}\sim 15$\,eV. Note that the O$(2p)$ sector in this Emery-like model can host at most four electrons per layer. Since the reduced nickelates generally possess a rather large charge-transfer energy compared to, e.g. cuprates, the major part of the O$(2p)$ states is located further away from the low-energy region. The spectral functions in Fig.~\ref{fig:dc_scan_spectra}(a) show that the OSMT in the $d_{x^2-y^2}$ orbital is only reached for $V_{\rm dc}$ in this latter range. For larger $V_{\rm dc}$, the $d_{z^2}$ occupation increases to $n_z\simeq1.77$ at $V_{\rm dc}=19$\,eV and Hund-driven parallel spin alignment between both $e_g$ sectors reaches a minimum (cf. Fig.~\ref{fig:dc_scan_spectra}(b)).

The low-temperature calculation at $T=50$\,K for $V_{\rm dc}=15$\,eV double-counting strength yields spectral functions and self-energies resembling the $e_g$-only single-site DMFT calculation at strong coupling (see Fig.~\ref{fig:oxygen_cooling}). Thus for a total filling of 13 electrons of the $e_g+p_{x,y}$ model, the interacting $e_g$ physics survives explicit ligand participation, when the ligand-hole formation tends to zero. Again, as it turns out the $d_{x^2-y^2}$-based OSMT scenario only takes place in the latter case when allowing for explicit O$(2p)$ degrees of freedom in the current model setting.

To check the possible influence of O-$p_z$ orbitals, an additional examination retaining the full oxygen $2p$ manifold (twelve $2p$ orbitals and 29 electrons per unit cell) at $T=100$\,K using $U=10$\,eV, $J_{\rm H}=1$\,eV and $V_{\rm dc}=15$\,eV was performed and yielded the identical qualitative result. 

\section{Comparison with high-pressure L\MakeLowercase{a}$_3$N\MakeLowercase{i}$_2$O$_7$}\label{sec:comparison}
\begin{figure}[!t]
    \centering
    \generatefigure{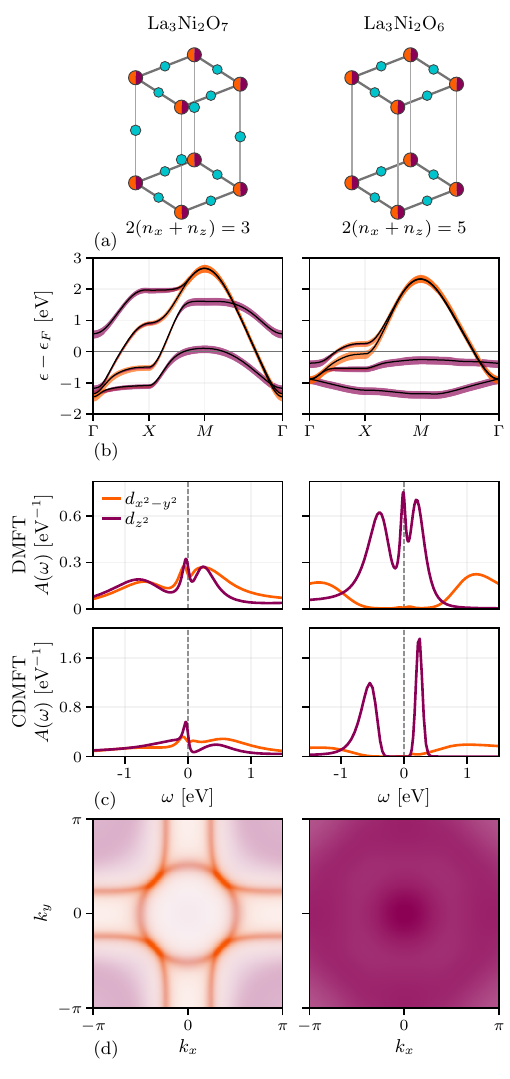}{\linewidth}
    \caption{Comparison of La$_3$Ni$_2$O$_7$ (left column)
    and La$_3$Ni$_2$O$_6$ (right column).
    (a) Idealized bilayer structures and low-energy Ni-$e_g$ fillings. 
    (b) Wannier dispersions with orbital weights.
    (c) Local spectra at $T=300$\,K from single-site DMFT at
    $(U,J_{\rm H})=(10,1)$\,eV and CDMFT at
    $(U,J_{\rm H})=(5,1)$\,eV, respectively. 
    (d) Single-site DMFT Fermi-level spectral weight in the $k_z=0$
    plane at $T=300$\,K, $U=10$\,eV and $J_{\rm H}=1$\,eV. Each map is normalized separately.
    Orange and magenta denote the Ni-$e_g$ orbitals, respectively.}
    \label{fig:nickelate_comparison_overview}
\end{figure}
Finally, we take the opportunity to compare essential features of the correlated electronic structure of La$_3$Ni$_2$O$_6$ to those of its famous high-pressure/thin-film superconducting RP sibling, the La$_3$Ni$_2$O$_7$ compound (see Fig.~\ref{fig:nickelate_comparison_overview}(a)). The model Hamiltonian is based on the high-pressure $Fmmm$ phase of the latter RP nickelate~\cite{lechermann-low25} and the further use of the term ``La$_3$Ni$_2$O$_7$'' in this section refers to this choice.
The comparison is made on the minimal effective Ni-$e_g$ modeling level~\cite{luo23} with all O$(2p)$ states integrated out. 

A key difference between both nickelate bilayers lies in the missing apical oxygens for La$_3$Ni$_2$O$_6$, which results first in a different filling of the effective low-energy Ni-$e_g$ manifold. Summing over both layers gives $2(n_x+n_z)=5$ electrons per dimer in the reduced compound and $2(n_x+n_z)=3$ in La$_3$Ni$_2$O$_7$. Thus, on a formal model level, both compounds reside on either side of the half-filled four-electron setting
of a two-orbital two-site interacting system.
A second important implication of the missing apical oxygens is given by the dissimilar bonding structure across the bilayer.
While La$_3$Ni$_2$O$_6$ is dominated by $dd$-bonding from Ni-$d_{z^2}$, resulting in a
standard bonding/antibonding Summing over bothmolecular-orbital (MO) picture layers gives $2(n_x+n_z)=5$ electrons per dimer in the reduced compound and $2(n_x+n_z)=3$ in La$_3$Ni$_2$O$_7$. Thus, on a formal model level,, the interlayer La$_3$Ni$_2$O$_7$ chemistry is ruled by $dp$-bonding from Ni-$d_{z^2}$ and O-$p_z$, leading here to bonding, nonbonding and antibonding MOs~\cite{lechermann-low25,foy25}. 
Note that for La$_3$Ni$_2$O$_7$, the ($d_{z^2}$-antisymmetric) bonding state is fully occupied and does not contribute to the low-energy manifold. Instead, the ($d_{z^2}$-symmetric) nonbonding and ($d_{z^2}$-antisymmetric) antibonding states are the low-energy contributions from the $d_{z^2}$ orbital sector. Whereas in La$_3$Ni$_2$O$_6$ the low-energy $d_{z^2}$ sector is nearly completely filled on the DFT level, it is near half filling in La$_3$Ni$_2$O$_7$ (cf. Fig.~\ref{fig:nickelate_comparison_overview}(b)). The crystal field splitting $\Delta_{\rm cf}$ between effective low-energy Ni-$(d_{x^2-y^2},d_{z^2})$ turns out much larger for the reduced compound, since the energy shift from hybridization with the bridging O-$p_z$ orbital is absent (see Tab.~\ref{tab:wannier_hoppings}). The nearest-neighbor in-plane $d_{z^2}$ hopping is much larger in magnitude for the RP compound, also here because of the coherent aligning from ligand hybridization for both Ni-$e_g$ orbital sectors. The interlayer hopping for $d_{x^2-y^2}$ is even smaller in magnitude for the RP compound, while $|t_{zz}^\perp|$ is larger for La$_3$Ni$_2$O$_7$ as expected from the favorable bridging $dp$-bonding.

Figure~\ref{fig:nickelate_comparison_overview}(c) compare the orbital-resolved single-site DMFT ($U=10$\,eV) 
and CDMFT ($U=5$\,eV) spectra of both compounds in the strong coupling limit. The spin-summed occupations $(n_x,n_z)$ per
Ni in La$_3$Ni$_2$O$_7$ are $(0.68,0.82)$ in single-site DMFT and
$(0.64,0.86)$ in CDMFT (comparing to $(1.00,1.51)$
and $(1.00,1.49)$ for La$_3$Ni$_2$O$_6$), respectively. The La$_3$Ni$_2$O$_7$ nickelate remains in a correlated-metallic regime in both calculations, with only minor correlation-induced interorbital charge transfers and no pronounced orbital differentiation on the spectral level, though the $d_{z^2}$ orbital is somewhat more strongly correlated than the $d_{x^2-y^2}$ one. Strong correlations do not induce Mottness here, since the $d_{z^2}$-nonbonding state is nearly filled, and the remaining single $d_{x^2-y^2}$ electron is delocalized across the bilayer~\cite{lechermann-low25}. Also in CDMFT, the interlayer $d_{x^2-y^2}$ hopping is too weak to favor Mott localization in a possible B/AB state. 
\begin{table}[t]
    \centering
    \begin{tabular}{lrr}
\hline
Parameter (eV) & La$_3$Ni$_2$O$_6$ & La$_3$Ni$_2$O$_7$ \\
\hline
$\Delta_{\rm cf}=\epsilon_x-\epsilon_z$ & 1.325 & 0.161 \\
$t^{\parallel}_{xx}$ & -0.388 & -0.484 \\
$t^{\parallel}_{zz}$ & 0.023 & -0.133 \\
$|t^{\parallel}_{xz}|$ & 0.048 & 0.256 \\
$t^{\perp}_{xx}$ & -0.036 & -0.008 \\
$t^{\perp}_{zz}$ & -0.430 & -0.783 \\
$t^{\rm diag}_{xx}$ & 0.093 & 0.063 / 0.067 \\
$t^{\rm diag}_{zz}$ & 0.008 & -0.022 / -0.025 \\
$t^{12,\parallel}_{xx}$ & -0.002 & -0.007 \\
$t^{12,\parallel}_{zz}$ & 0.035 & 0.001 \\
$|t^{12,\parallel}_{xz}|$ & 0.041 & 0.016 \\
\hline
\end{tabular}

    \caption{Selected matrix elements of the effective Ni-$e_g$ Wannier Hamiltonians: $\parallel$ connects nearest Ni neighbors within a layer; $\perp$ connects vertically aligned Ni sites across the layer; $12,\parallel$ connects different layers with an additional in-plane nearest-neighbor displacement. The superscript $\mathrm{diag}$ denotes in-plane next-nearest neighbors. Two values separated by a slash distinguish the inequivalent diagonal directions in La$_3$Ni$_2$O$_7$.}
    \label{tab:wannier_hoppings}
\end{table}
The resulting Fermi surface displays multiorbital sheets on the present model level~\cite{luo23,ryee24}
(cf. Fig.~\ref{fig:nickelate_comparison_overview}(d), left panel). Note
that within DFT+sicDMFT, non-Fermi-liquid characteristics are identified for La$_3$Ni$_2$O$_7$ at low temperature~\cite{lechermann23}.
On the other hand, the $d_{z^2}$ sector is nearly completely filled for the reduced nickelate at weak coupling, thus rendering charge transfer towards $d_{x^2-y^2}$ favorable to lower the Coulomb-repulsion cost. Therefore half-filled local Mottness is achievable in the $d_{x^2-y^2}$ sector, giving
rise to an OSMT scenario in single-site DMFT. Because $|t_{zz}^{\perp}|\gg |t_{xx}^{\perp}|$ within the reduced bilayer, at strong coupling CDMFT proves furthermore effective to also localize the electron in the established AB state for La$_3$Ni$_2$O$_6$. The La$_3$Ni$_2$O$_6$ Fermi surface from single-site DMFT
is dominated by the NFL character of the flat $d_{z^2}$ low-energy weight on the present model level (cf. Fig.~\ref{fig:nickelate_comparison_overview}(d), right panel). 

\begin{figure}[!t]
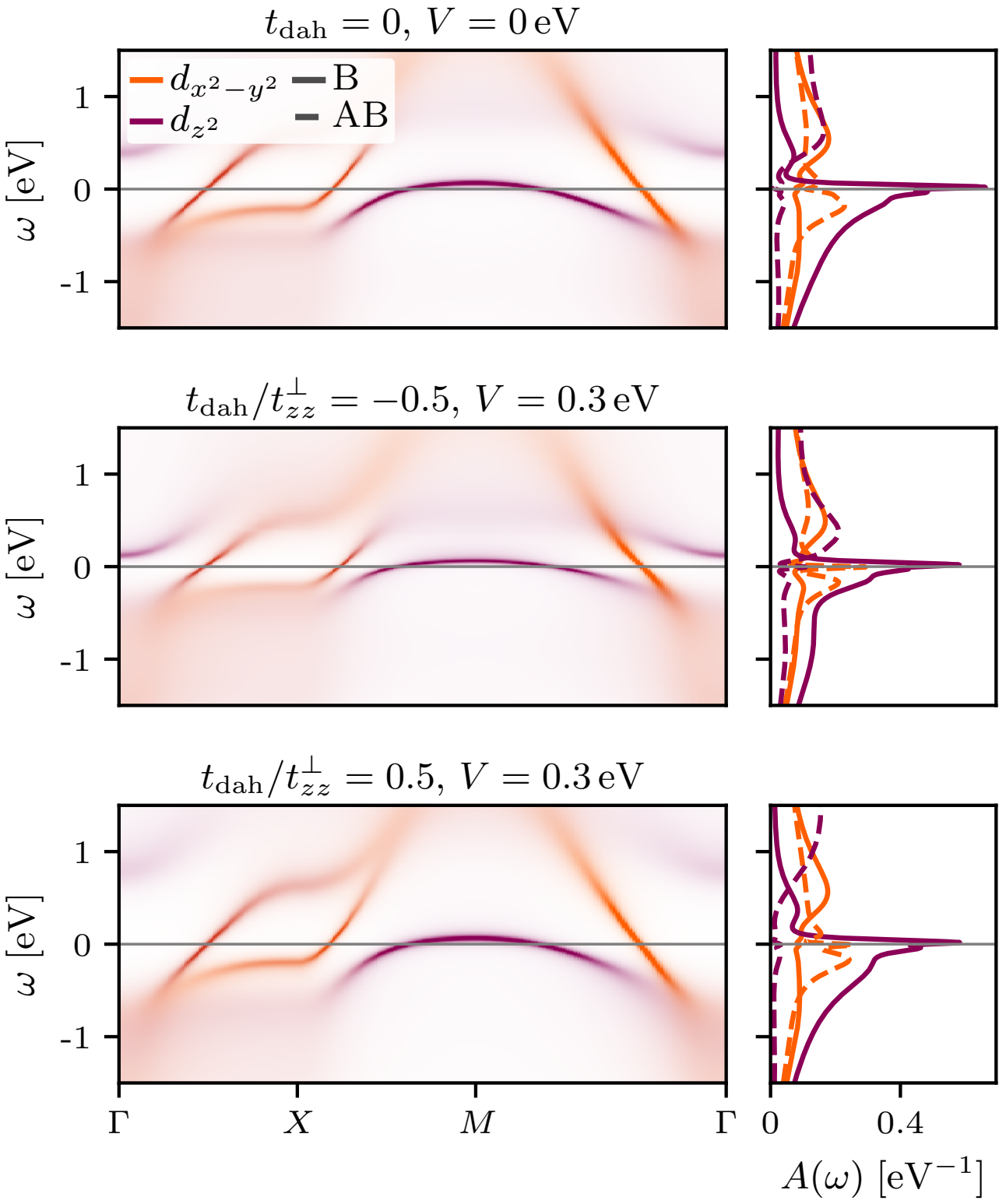

    \centering
    \generatefigure{\dahsevenstem}{\linewidth}
    \caption{Effect of nonlocal Coulomb interactions for La$_3$Ni$_2$O$_7$ in CDMFT (as in Fig.~\ref{fig:dah_comparison_326}) for $U=\SI{3}{\electronvolt}$, $J_{\rm H}=\SI{0.75}{\electronvolt}$ and $T=100$\,K. Top: only local Coulomb terms. Middle: opposite-sign $t_{\mathrm{dah}}\simeq\SI{0.39}{\electronvolt}$. Bottom: same-sign $t_{\mathrm{dah}}\simeq-\SI{0.39}{\electronvolt}$.}
    \label{fig:dah_comparison_327}
\end{figure}

For completeness, we also include the discussed nonlocal Coulomb interactions of interlayer and DAH kind (see Sec.~\ref{nonlocC}) in the CDMFT description of La$_3$Ni$_2$O$_7$, and the results for the $k$-resolved spectral function are displayed in Figure~\ref{fig:dah_comparison_327}. The opposite-sign DAH term shifts the unoccupied AB $d_{z^2}$ weight toward the Fermi level, while the same-sign term shifts it to higher energy. There is, however, no strong modification of the immediate low-energy regime very close to the Fermi level. Importantly, the Fermi-liquid metallicity of model  La$_3$Ni$_2$O$_7$ survives the nonlocal terms studied here at $T=100$\,K. 

\section{Summary and Discussion}
We presented a thorough investigation of the interacting electronic system of La$_3$Ni$_2$O$_6$, believed to be dominated by (effective) Ni-$e_g$, i.e. $d_{x^2-y^2}$ and $d_{z^2}$ orbitals, at low energy. Here, the work was performed on a model-Hamiltonian low-energy level employing different state-of-the-art perspectives based on paramagnetic DMFT. Furthermore, a paramagnetic DFT+sicDMFT study from the fully realistic all-energy perspective has been performed prior to the current investigation~\cite{Lechermann2025_Interplay}. 
State-of-the-art DFT+DMFT investigations of this reduced bilayer compound have moreover been reported in paramagnetic~\cite{labollita22} and antiferromagnetic~\cite{liumin26} settings. In addition, note that there is also a DFT+DMFT account of akin Nd$_3$Ni$_2$O$_6$~\cite{worm22}.

Very intriguingly, essentially each of these different approaches results also in a different electronic low-energy scenario for this reduced nickelate bilayer. The DFT+DMFT approaches resulted either in a paramagnetic Fermi-liquid or in an antiferromagnetic small-gap insulator. On the other hand, DFT+sicDMFT describes a $d_{x^2-y^2}$-based OSMT scenario with additional (pseudo)gapping of $d_{z^2}$, hence a more sophisticated type of insulating solution.
On the model-Hamiltonian level discussed in this work, single-site DMFT at strong coupling (either in a minimal effective $e_g$ or an Emery-like $e_g+p_{x,y}$ setting) confirms the given OSMT scenario, yet retains the metallic behavior of the $d_{z^2}$ sector. As shown, the obtained OSMT picture builds up on the specific characteristics given by bandwith, crystal field and Hund exchange.
However, that metallicity is not of Fermi-liquid kind, but displays a strong non-Fermi-liquid nature, which is non-surprising for itinerant electrons scattering within an orbital-selective Mott phase. But surprisingly in CDMFT, the $d_{x^2-y^2}$ Mottness is completed by Mott localization of $d_{z^2}$ electrons in the interlayer antibonding state. Such a Mott-insulating multiorbital state where one orbital sector localizes on the molecular-orbital level, and the remaining one on the on-site level is rather peculiar. Given those results, one might argue that we scanned the Hubbard $U$ over a rather
wide range and did not specify "the good" $U$ for this compound. However, our point is not to focus on such a latter value (which is anyway very hard to define/compute for a realistic material), but to become convinced that this compound resides in the strong-coupling limit, where the qualitative features are rather robust against moderate variations of $U$.

The richness of realistic/model (C)DMFT solutions for La$_3$Ni$_2$O$_6$ points to a very challenging complexity of this interacting materials system. We employed additional nonlocal Coulomb interactions in the CDMFT treatment, such as interlayer repulsion and density-assisted hopping terms, to possibly align certain findings, but no qualitative changes of the main result were achieved. The comparison to a corresponding low-energy assessment of high-pressure La$_3$Ni$_2$O$_7$ proves instructive
and highlights the different interlayer-bonding chemistry as key to the decisively different low-energy physics of both bilayer nickelates. Note that the metallic state of the RP compound with intact NiO$_6$ octahedra persists in all our (C)DMFT calculations for this compound. On the contrary, albeit superconductivity is apparently not
a competing ground state in stoichiometric La$_3$Ni$_2$O$_6$, its otherwise very intricate electronic characterization should be due to the strikingly different setting for $d_{x^2-y^2}$ and $d_{z^2}$.

From the experimental point of view, the apparent existence of strong local moments but absence of long-range magnetic order~\cite{roberts-warren13,326-junjie} on a non-frustrated lattice geometry may indeed give reason for an OSMT scenario. Moreover, the semiconducting behavior observed in single crystals even upon partial Sm substitution of the La sites~\cite{326-junjie}, is hard to explain from a conventional Mott scenario. The DFT+sicDMFT result is closest to these findings in that its $d_{z^2}$ (pseudo)gap is close in scale to the lower transport activation energy~\cite{liu23}, suggesting an NFL instability towards (pseudo)gap formation on top of the OSMT background. Note that the present single-site model-DMFT results corroborate the Mott-localized $d_{x^2-y^2}$ and the NFL-behaving $d_{z^2}$
sector from that realistic DMFT study. Yet the $d_{z^2}$ instability toward (small-)gap opening is missing in our single-site models. Possible reasons include the substantial downfolding of the correlated subspace,
the interplay between the oxygen SIC and Ni correlations or the lack of charge self-consistency in the latter case. One may, e.g. envision that the additional feedback provided in the charge self-consistent framework is relevant to destabilize the (possibly fragile) NFL state. As shown here, the sole explicit inclusion of the O$(2p)$ states in the model-DMFT on the single-site level is not sufficient to drive the system (quasi)insulating. On the other hand, the CDMFT calculations for the basic $e_g$ model open up another possibility for a net gap opening. The complete sophisticated Mott transition found from there gives way to a not too large gap of $\sim 0.6$\,eV. While still an order of magnitude larger than the experimental gap, further renormalization on a more-advanced model or a true realistic level could bring that value closer to experimental findings. In other words, an explicit interlayer self-energy could still play a relevant role in the understanding of the intriguing correlation physics. A Kondo-lattice mechanism based
on the OSMT scenario remains a possible explanation for the anomalous (quasi)insulating state. But the present model studies may point to an additional relevance of interlayer correlations for the instability of the metallic regime.

More theoretical work is necessary for sophisticated La$_3$Ni$_2$O$_6$ to fully understand the dominant low-energy physics.
For instance, it would be interesting to apply the $GW$ plus extended dynamical mean-field theory ($GW$+EDMFT) scheme~\cite{biermann03,sunkotliar04} for this compound, which in a recent implementation was applied to the perovskite-nickelate LaNiO$_3$~\cite{chianan26} with resulting local Coulomb interactions identical to the ones used in a prior DFT+sicDMFT study~\cite{lechermann22-la}. Complementary techniques/approaches outside the DMFT realm would also be helpful to address the challenging strong correlation
physics from a different perspective.
On more general grounds, the concerted effects of multiorbital manifolds, ligand contributions and nonlocal correlations have to be treated at a more advanced level than is provided by current state-of-the-art approaches in the area of strongly correlated materials. We also hope that this work and previous theoretical studies stimulate further experimental investigations of the reduced bilayer nickelate.

\section*{Acknowledgements}
Computations were performed partly on the HPC cluster Elysium
of the Ruhr University Bochum, supported by the DFG
(INST 213/1055-1). Claude Opus 5.5 (Anthropic) was used to assist with data analysis and plotting.
The authors reviewed and verified all outputs and take full responsibility for
the content of this work.

\interlinepenalty=10000
\bibliography{references}
\end{document}